\documentclass{appolb}
\usepackage{graphicx}
\usepackage{wrapfig}
\newcommand{\be}{\begin{equation}}
\newcommand{\ee}{\end{equation}}
\newcommand{\bea}{\begin{eqnarray}}
\newcommand{\eea}{\end{eqnarray}}

\newcommand{\dprime}{{\prime\mkern-1.2mu\prime}}
\makeatletter

\renewcommand\section{\@startsection {section}{1}{\z@}%
                                   {1.8ex \@plus 0.3ex \@minus .2ex}%
                                   {0.8ex \@plus .2ex}%
                                   {\normalfont\normalsize\bfseries\mathversion{bold}\centering}}
\renewcommand\subsection{\@startsection{subsection}{2}{\z@}%
                                     {1.5ex \@plus 0.3ex \@minus .2ex}%
                                     {0.6ex \@plus .2ex}%
                                     {\normalfont\normalsize\it\centering}}
\makeatother

\begin{document}
\setlength{\abovedisplayskip}{6pt plus 2pt minus 2pt}
\setlength{\belowdisplayskip}{6pt plus 2pt minus 2pt}
\setlength{\abovedisplayshortskip}{3pt plus 1pt minus 1pt}
\setlength{\belowdisplayshortskip}{3pt plus 1pt minus 1pt}
\bibliographystyle{ieeetr}
\title{Nuclear response theory toward the spectroscopic accuracy frontier for astrophysically relevant resonances%
\thanks{Presented at 59th Zakopane Conference on Nuclear Physics, {\it Extremes of the Nuclear Landscape}, Zakopane, Poland, 30 August–6 September, 2026.}%
}
\author{Elena Litvinova and Sumit Bhattacharjee
\address{Western Michigan University, Kalamazoo MI 49008, USA}
%\\[3mm]
%{Third Author % of different affiliation
%\address{affiliation}
%}
%\\[3mm]
%the Name(s) of other Author(s)
%\address{affiliation}
%
}
\maketitle
\begin{abstract}
We present selected results on nuclear excitation spectra obtained with recent advances in nuclear many-body theory. The microscopic approach is based on a model-independent quantum field theory framework, enabling controllable approximations for the response function via cluster decomposition of the dynamical kernel of the Bethe-Salpeter-Dyson equation (BSDE). A special focus is placed on the emergent scale of the quasiparticle-vibration coupling (qPVC) with the order parameter associated with the qPVC vertex and the systematic treatment of the nuclear many-body problem following a qPVC-based hierarchy.  
Low-multipole neutral and charge-exchange resonances in medium-mass nuclei are discussed in the context of the role of high-complexity configurations in reproducing spectral data. Finite-temperature theory and implementations for the spin-isospin responses are reviewed in light of the astrophysical applications. Recent developments in computing transitions between nuclear excited states, providing a microscopic alternative to statistical descriptions, are considered a promising new avenue for supporting experimental programs and stellar modeling.
\end{abstract}
  
\section{Introduction}
Developing a unified and quantitatively accurate theoretical description of nuclear structure remains one of the most challenging unsolved problems in physics, owing to two fundamental difficulties: the uncertain nature of the underlying nucleon-nucleon interaction and the formidable complexity of the strongly coupled quantum many-body problem.
Experimental data provide essential empirical constraints for addressing these challenges: nucleon-nucleon scattering data, spanning a broad range of energies and scattering angles, inform the construction of the underlying interaction, while a diverse set of experimental probes sensitive to nuclear collective behavior provides stringent tests of theoretical descriptions of the many-body dynamics. The latter typically access directly nuclear excited states, particularly those of resonance character located in a relatively broad energy region from a few to a hundred MeV. 

Nuclear response to these probes, quantified by strength functions (SFs), is an indispensable input for astrophysical modeling. The SFs, in turn, are solutions to the multiscale nuclear many-body problem, where exact formulations are intractable for most nuclear systems and standard approximations yield inaccurate results. Among the most demanding are the r-process nucleosynthesis and the core-collapse supernova (CCSN) simulations. 
The inaccuracies are known to propagate into large uncertainties in the isotopic abundances and CCSN signatures \cite{MumpowerSurmanMcLaughlinEtAl2016,Langanke2021,MartinezPinedo2023}.
Experimental benchmarking of the SFs is heavily constrained because the short-lived nuclei driving cataclysmic astrophysical events are largely inaccessible in the laboratory, and extreme stellar environments remain difficult to simulate. %Additionally, nuclear SFs for stellar phenomena are required in a range of finite temperatures, which is difficult to probe experimentally. 

The practical frontier is therefore defined by the effort to deliver the most fundamental feasible framework alongside higher accuracy. Specifically, considerable progress has recently been made on constructing the relativistic nuclear field theory (RNFT), bridging the fundamental knowledge about strong and electroweak interactions of the Standard Model of particle physics and exact equations of motion for fermionic correlation functions (CFs) in strongly correlated media.
Based on rigorous quantum field theory but essentially non-perturbative, the covariant energy density functional (CEDF) \cite{VretenarAfanasjevLalazissisEtAl2005} based version of
% and relying on a few universal parameters, 
RNFT showed 
advanced performance and predictive power in the description of various nuclear structure phenomena across the nuclear chart. Leading approximations in the quasiparticle-vibration coupling (qPVC) already capture the emergent collectivity in the nuclear SFs beyond the more basic quasiparticle random phase approximation (QRPA) \cite{LitvinovaRingTselyaev2008,LitvinovaRingTselyaev2013,LitvinovaSchuck2019}. Furthermore, RNFT has enabled resolving several major long-standing controversies, from the weak processes \cite{RobinLitvinova2016,Robin2019,LitvinovaRobinWibowo2020,Litvinova2021b} to the nuclear compressibility \cite{Litvinova2023}.
%, by tackling emergent collectivity across energy scales.
% via a general class of CFs. 
%

%%%%%%%
RNFT is self-consistent and parameter-free in the dynamical sector, organized around the qPVC emergent power counting, enabling a systematically improvable hierarchy of approaches to the nuclear SFs. It is also free from artificial adjustable parameters, such as proton-neutron pairing, effective axial-vector coupling, and (in most cases) quenching scalings, in contrast to QRPA, which ignores essential qPVC effects, and the shell model with complex configuration interactions, which is only feasible in limited low-energy intervals. In its initial applications to astrophysically relevant phenomena \cite{LitvinovaRobinWibowo2020,Litvinova2021b}, RNFT has demonstrated strong potential to become the method of choice for stellar modeling, capable of providing a consistent and reliable nuclear physics input of better quality with a feasible increase in computational resources as compared to simplistic models. In this contribution, we expand on the latter capabilities and outline possible further steps toward this goal.

\section{Nuclear response theory}

For several decades, a considerable effort was dedicated to the refined computation of the nuclear response, which is critical for many frontier applications but remains a challenge. 
Bare nucleon-nucleon (NN) interactions were employed \cite{PapakonstantinouRoth2009,Knapp:2014xja,Knapp:2015wpt} and higher configuration complexities were explored \cite{Ponomarev1999,LoIudice2012,Savran2011,Tsoneva:2018ven,Lenske:2019ubp} in the studies of medium-heavy nuclei, which indicated that complex configurations are responsible for fine spectral details.  Combining "ab initio" (i.e., using only the bare NN interaction as an input) equations of motion (EOMs) \cite{AdachiSchuck1989,DukelskyRoepkeSchuck1998,LitvinovaSchuck2019} and effective meson-exchange NN interaction \cite{VretenarAfanasjevLalazissisEtAl2005,PaarNiksicVretenarEtAl2004a,PaarVretenarKhanEtAl2007}, RNFT introduced self-consistent computation of nuclear response beyond QRPA, initially in leading approximation in qPVC \cite{LitvinovaRingTselyaev2008} and dubbed "relativistic quasiparticle time-blocking approximation" (RQTBA). It showed substantial improvement in the description of giant and pygmy resonances \cite{LitvinovaRingTselyaev2008,LitvinovaRingTselyaevEtAl2009,EndresLitvinovaSavranEtAl2010,LitvinovaRingTselyaev2013,Markova2025,Markova2024,Markova2026} and was adopted to evaluate $(n,\gamma)$ rates in \cite{LitvinovaLoensLangankeEtAl2009}.
Later on, the relativistic response theory was rebuilt in the framework of the relativistic EOM (REOM) \cite{LitvinovaSchuck2019},
extending RQTBA to higher configuration complexity. It was applied to various responses of medium-light nuclei with correlated three-particle-three-hole ($3p3h$) or six-quasiparticle ($6q$) configurations \cite{LitvinovaSchuck2019,Litvinova2023a} organized by qPVC in the excited-state wave functions. 
These studies revealed that this level of complexity is necessary for achieving spectroscopic accuracy, and the results may saturate quite fast with configuration complexity. Ref. \cite{Novak2024} verified that (i) the latter method can be pushed to heavier nuclei, where 
%and, for small systems, to arbitrary strong coupling, 
(ii) moderate configuration complexity ordered by the qPVC power counting may also be sufficient for spectroscopically accurate results, and
(iii) configuration complexity can serve for the uncertainty quantification of the many-body approach. 
On the formal level, REOM provided a link between the qPVC and the ab-initio dynamical kernels of the EOMs for the CFs in the nuclear medium \cite{RingSchuck1980,Schuck1976,AdachiSchuck1989,Danielewicz1994,DukelskyRoepkeSchuck1998,SchuckTohyama2016,LitvinovaSchuck2019,LitvinovaSchuck2020}.
It showed explicitly that in the regime of the NN intermediate coupling, 
the qPVC vertex acquires the role of an order parameter, 
which takes over the power counting of, e.g., chiral perturbation theory dominating the NN and few-nucleon systems and thus can be used to produce a hierarchy of converging approximations to nucleonic CFs \cite{Novak2024}. 
Thereby, REOM enables generalizing the previously existing concepts \cite{BohrMottelson1969,BohrMottelson1975,Broglia1976, BortignonBrogliaBesEtAl1977,BertschBortignonBroglia1983,Soloviev1992}  to more complex configurations and establishes a transparent link between the bare and effective NN interactions.
% and is being addressed by ongoing efforts.

%Our Ref. \cite{Litvinova2022} was focused on the details of the superfluid extension of the two-fermion EOM approach by working out the complete formalism with both static and %dynamical interaction kernels in the space of the Bogoliubov quasiparticles and keeping the full matrix structure of the Hartree-(Fock)-Bogoliubov (H(F)B) basis. 
%The major formal step was the unification of the particle-hole ($ph$) and particle-particle ($pp$) channels in one EOM with the qPVC dynamical kernel, unifying normal and pairing %phonons and thus extending the applicability of the complete theory and qPVC approximations to open-shell nuclei, which constitute the major part of the nuclear landscape. 
% summary on recent developments T=0
%
%
%
%
Recent applications addressed the astrophysical connections to the nuclear compressibility puzzle \cite{Litvinova2023}
%, the fine structure of the giant monopole resonance \cite{Bahini2024}, 
GDR systematics \cite{Markova2024}, and new aspects of the pygmy dipole resonance's (PDR) splitting \cite{Markova2025}. 
The approach including $6q$ configurations organized into a $2q\otimes 2phonon$ structure, where the phonon represents a correlated $2q$ pair, demonstrated improved performance as compared to the $4q$ ($2q\otimes phonon$) one of RQTBA for spherical nuclei in the calcium, nickel, and tin mass regions \cite{LitvinovaSchuck2019,Litvinova2023,Novak2024,Kelly2026,Kelly2026a} and, further, for transitional medium-mass nuclei \cite{Muescher2024,Li2026}. 
Ref. \cite{Li2026} advanced the RNFT response theory to transitions between excited states.
Finite-temperature extensions of RQTBA \cite{LitvinovaWibowo2018,LitvinovaRobinWibowo2020,Litvinova2021b} enabled calculations of nuclear resonances built on the compound nuclei and weak rates in stellar environments. The latter is designed to capture (i) thermal unblocking effects in the PDR energy region and (ii) the exponential enhancement of the radiative strength functions in the E $\to$ 0 limit, which are manifest in neutron capture. 
%%The latter enhancement occurs due to the universal detailed balance factor and thus shows up when resonant transitions occur between very close excited states in the %quasicontinuum.
% Such transitions are characteristic of predominantly magnetic response, so we plan to test this for the magnetic dipole resonance. Furthermore, 
%
%
Continuum effects become important in the PDR built on the compound nucleus, where they form a physical continuous strength distribution below the particle emission threshold. This was first demonstrated at the QRPA level with one-nucleon continuum \cite{LitvinovaBelov2013}. Lately, a better approach emerged \cite{Afanasjev2026} which can be generalized to finite temperature and elevated to the RQTBA level where the many-body continuum can be taken into account self-consistently. These recent advances %position RNFT as a premier, predictive framework equipped with every microscopic ingredient needed for kilonova, CCSN, and UHECR modeling.
set a path forward to systematic studies of astrophysically relevant nuclear SFs within the RNFT framework.

\section{Finite-temperature relativistic response theory beyond QRPA}
%\subsection{Results}
\label{FT-pnRTBA}

\subsection{Formalism and neutral resonances}
A finite-temperature (FT) extension of the relativistic time blocking approximation (RTBA) targeting the time-dependent part of the in-medium NN-interaction amplitude was formulated in the Matsubara Green function formalism \cite{LitvinovaWibowo2018,WibowoLitvinova2019}. In this first implementation, superfluidity was neglected (it disappears quickly with temperature $T$ and vanishes below or around $T = 1$ MeV in medium-heavy nuclei). 
The dipole response of medium-mass Ca, Ni and Sn nuclei in a wide range of temperatures was investigated and showed consistency with the existing experimental data on the 
GDR's width and with Landau theory. It explained the critical phenomenon of the disappearance of the GDR at high temperatures and predicted an enhancement of the low-energy 
dipole strength with increasing temperature, taking into account spreading effects
\cite{LitvinovaWibowo2018,WibowoLitvinova2019}. Monopole and quadrupole strengths and single-particle spectra were studied to assess the impact of their 
temperature evolution on the nuclear equation of state \cite{LitvinovaWibowo2019,Wibowo2020a}. The dipole strength at low temperatures is a critical input for extracting the $(n,\gamma)$ rates in stars.

\subsection{Gamow-Teller GT$^+$ response and EC rates: a low-energy enhancement}
The finite-temperature proton-neutron RTBA (FT-pnRTBA) was developed as a generalization of FT-RTBA to charge-exchange (isospin-flip) excitations. Gamow-Teller (GT$^-$) and spin dipole (SD$^-$) responses of the r-process waiting-point nuclei $^{78}$Ni and $^{132}$Sn at finite temperature were investigated for the potential of FT-pnRTBA to provide predictions of the beta ($\beta$) decay rates in hot astrophysical environments, 
taking into account both allowed (GT$^-$) and first-forbidden (FF) SD$^-$ transitions \cite{LitvinovaRobinWibowo2020}. It was found that starting from temperatures of $T\approx 0.5-0.75$ MeV, both GT$^-$ and SD$^-$ low-energy transitions become gradually enhanced with increasing temperature.
The $\beta$-decay half-lives were calculated according to Behrens and Buehring \cite{Behrens1971} at the values of electron density lg$(\rho Y_e)$ relevant to the r-process.
The main observations are that the spreading of the low-energy tails of the GT$^-$ strength due to thermal unblocking shortens the $\beta$-decay lifetimes as the temperature grows. At the same time, the contribution of FF transitions to the $\beta$-decay rates becomes more significant. The qPVC effects were found to be important at all temperatures up to 2 MeV. 

Further, in Ref.  \cite{Litvinova2021b}, FT-pnRTBA was applied to spin-isospin transitions in the GT$^+$ channel, which dominate the EC rates in CCSN. Calculations for the neutron-rich $^{78}$Ni and surrounding even-even nuclei, associated with a high-sensitivity region of the nuclear chart in the context of the CCSN 
simulations, indicated that the inclusion of the qPVC correlations beyond FT-pnRRPA leads to substantially higher rates under the typical thermodynamic conditions \cite{Litvinova2021b}.  As a consequence, they may further reduce the electron-to-baryon ratio, lowering the pressure and promoting gravitational collapse. The concurrent increase of the neutrino flux intensifies the effective cooling that, in turn, allows heavy nuclei to survive the collapse.

While an extension of the study \cite{Litvinova2021b} to a larger set of nuclei around $^{78}$Ni \cite{Pascal2020} is in progress, here we focus on some specific features of the FT-GT$^+$ strength and the EC rate extraction at higher temperature. The starting point is solving BSDE for the frequency $\omega$ (energy $E$) and  temperature $T$ dependent response function ${\cal R}(\omega,T)$ which reads:
\bea
{\cal R}_{np^{\prime},pn'}(\omega,T) = \tilde{\cal R}_{np}(\omega,T) \delta_{pp'} \delta_{nn'} + \nonumber\\
+ \tilde{\cal R}_{np}(\omega,T) \sum\limits_{p^{\dprime}n^{\dprime}} 
{\tilde{\cal W}}_{np^{\dprime},pn^{\dprime}}(\omega,T) 
{\cal R}_{n^{\dprime}p',p^{\dprime}n'}(\omega,T).
\label{bse3}
\eea
Here the lower $p$, $n$ indices stand for the proton and neutron single-particle basis states obtained within the self-consistent thermal relativistic mean field (TRMF) \cite{LitvinovaWibowo2018,WibowoLitvinova2019}. $\tilde{\cal R}(\omega,T)$ is the uncorrelated proton-neutron propagator
\begin{equation}
\tilde{\cal R}_{np}(\omega,T) = \frac{n_{pn}(T)}{\omega - \varepsilon_{n} + \varepsilon_{p} } 
\label{resp0}
\end{equation}
with $n_{pn}(T) = n_{p}(T )- n_{n}(T)$, where $n_{p,n}(T)$ are the thermal Fermi-Dirac occupancies. The kernel ${\tilde{\cal W}}(\omega,T)$ is the interaction amplitude: 
\be
{\tilde{\cal W}}_{np',pn'}(\omega,T) = \tilde{V}%
_{np',pn'}(T)
%\nonumber \\
+ \Phi_{np',pn'}(\omega,T).
\label{W-omega-tba}%
\ee
The static part of the interaction $\tilde{V}$ is the $\pi$ and $\rho$ meson-exchange plus the Landau-Migdal term ${\tilde V}_{\delta\pi}$, constraining the short-range behavior:
\be
{\tilde V} =  {\tilde V}_{\rho} + {\tilde V}_{\pi} + {\tilde V}_{\delta\pi}. 
\label{mexch}
\ee
The $\rho$-meson is parametrized according to Ref. \cite{Lalazissis1997}, the pion-exchange is treated as in free space, and the strength of the last term is adjusted to the GT$^-$ response of $^{208}$Pb \cite{PaarNiksicVretenarEtAl2004a}, in the absence of the explicit Fock term \cite{LongVanGiaiMeng2006,LiangVanGiaiMengEtAl2008,LiangZhaoRingEtAl2012}.
The amplitude $\Phi(\omega,T)$ comprises the leading dynamical effects of qPVC in the FT $ph\otimes phonon$ approximation:
\begin{eqnarray}%
\Phi_{np',pn'}^{(ph)}(\omega,T)  = \frac{1}{n_{p'n'}(T) } 
\sum\limits_{p^{\dprime}n^{\dprime}\mu} \sum\limits_{\eta_{\mu}=\pm1}
\eta_{\mu} \xi^{\mu\eta_{\mu};n^{\dprime}p^{\dprime}}_{np,n'p'}  
%\zeta^{\mu\eta_{\mu}\ast}_{34,56}\times 
\nonumber \\
\times\frac{ \bigl(N(\eta_{\mu}\Omega_{\mu},T) + n_{p^{\dprime}}(T)\bigr)\bigl(n(\varepsilon_{p^{\dprime}}-\eta_{\mu}\Omega_{\mu},T) - n_{n^{\dprime}}(T)\bigr)}{\omega-\varepsilon_{n^{\dprime}}+\varepsilon_{p^{\dprime}}-\eta_{\mu}\Omega_{\mu} }. 
%\nonumber\\
\label{phiph}%
%\end{align}
\end{eqnarray} 
The phonon vertex matrices $\zeta^{\mu\eta_{\mu}}$ consisting of the qPVC vertices $\gamma_{\mu}$
\bea
\xi^{\mu\eta_{\mu};56}_{12,34} &=& \zeta^{\mu\eta_{\mu}}_{12,56}\zeta^{\mu\eta_{\mu}\ast}_{34,56}, \ \ \ \ \ \ 
%\ee
%\be
\zeta^{\mu\eta_{\mu}}_{12,56} = \delta_{15}\gamma^{\eta_{\mu}}_{\mu;62} - \gamma^{\eta_{\mu}}_{\mu;15}\delta_{62},\nonumber\\
\gamma_{\mu;13}^{\eta_{\mu}} &=& \delta_{\eta_{\mu},+1}\gamma_{\mu;13} + \delta_{\eta_{\mu},-1}\gamma_{\mu;31}^{\ast}
\label{phonons}
\eea
are calculated separately within the finite-temperature relativistic RPA (FT-RRPA) approach based on the TRMF, together with the phonon frequencies $\Omega_{\mu}$, as described in Refs. \cite{LitvinovaWibowo2018,WibowoLitvinova2019}.
 The index "$\mu$" in Eqs. (\ref{phiph}, \ref{phonons}) stands for the phonon quantum numbers at the given temperature: angular momentum, parity, and frequency, and the number indices stand for the single-particle states of the same isospin.
 The phonon thermal occupancies 
$N(\Omega,T) = 1/ (e^{\Omega /T}-1)$ in Eq. (\ref{phiph}) describe the modes emitted and absorbed by proton-neutron pairs propagating in the intermediate states with complex configurations.
The GT$^+$-SF ${\tilde S}(\omega)$ reads:
\be
{\tilde S}(E,T) = -\frac{1}{\pi} \lim\limits_{\Delta \to 0} \mbox{Im} \langle V^{(0)} {\cal R}(E + i\Delta,T) V^{(0)\dagger}\rangle , \ \ \ \ \ \ \ 
V^{(0)}_{GT_+} = \sum\limits_{i=1}^A \Sigma(i)\tau_+(i),
\label{specfun}
\ee
%expressed via the polarizability $\Pi(\omega)$ 
%\be
%\Pi (\omega + i\Delta) = \langle V^{(0)} {\cal R} V^{(0)\dagger}\rangle = 
%\sum\limits_{\nu} \frac{B_{\nu}}{\omega - \omega_{\nu} + i\Delta}. 
%\label{polarizability}
%\ee
%In this work we focus on the raising Gamow-Teller (GT$_+$) operator as an external field:%and spin multipole (SL) external fields:
%\be
% \\
%V^{(0)\lambda}_{SL\pm} = \sum\limits_{i=1}^{A} r^L(i)[\Sigma (i)\otimes Y_L(i)]^{\lambda}\tau_{\pm}(i),
%\label{extfield}
%\ee
 where $\Sigma$ is the relativistic spin operator. 
 %\vspace{-0.3cm}
\begin{figure}[htb]
\centerline{%
\includegraphics[width=10.4cm]{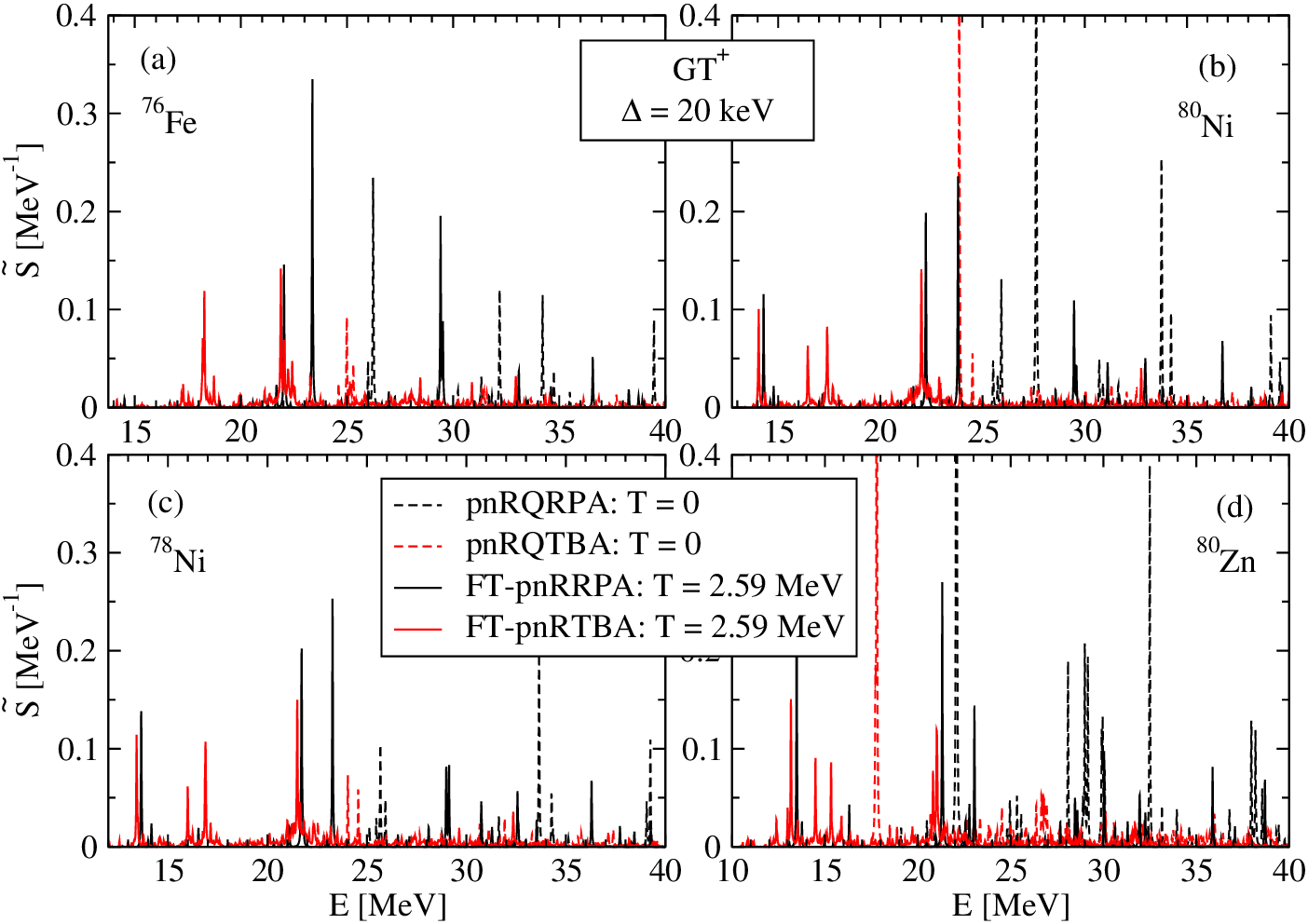}}
\caption{Temperature dependence of the GT$^{+}$ SFs of the doubly magic neutron-rich nucleus $^{78}$Ni (c) and even-even open-shell neighbors (a,b,d): $T = 0$  pnRQRPA and pnRQTBA (dashed curves) vs $T = 2.59$ MeV  FT-pnRRPA vs FT-pnRTBA (solid curves).}
\label{GT+}
\end{figure}
The temperature dependence of the GT$^{+}$ SFs is demonstrated in Fig. \ref{GT+} for the doubly magic neutron-rich nucleus $^{78}$Ni and its even-even open-shell neighbors. The case of $^{78}$Ni is the cleanest because it is not superfluid at $T = 0$. Panel (c) thus enables a clear assessment of the thermal unblocking effects within both pnRRPA and pnRTBA, which are induced by (i) smearing the Fermi-Dirac occupancies in TRMF and in the uncorrelated propagator (\ref{resp0}) and (ii) self-consistent modification of both static and dynamic interaction kernels (\ref{W-omega-tba}, \ref{phiph}). This leads to a considerable GT$^+$ strength redistribution and the appearance of significant strength at lower energies. The open-shell nuclei are superfluid at $T=0$, and the transition to the non-superfluid phase contributes additionally to the strength redistribution and enhancement. 
While the detailed temperature evolution of the GT$^+$ strength and the associated EC rates at $0 \leq T \leq 2$ MeV in neutron-rich nuclei around $^{78}$Ni was considered in Ref. \cite{Litvinova2021b}, here we focus on the detailed balance effects on these quantities at temperatures beyond 2 MeV, which remain relevant for the CCSN trajectories \cite{Raduta2017}.
  
The final spectral function ${S}(E,T)$, which is used in the EC rate calculations, contains an additional factor due to the detailed balance \cite{WibowoLitvinova2019,Dzhioev2015}: 
\be
 \label{Strength}
S(E,T)=\frac{{\tilde S}(E,T)}{1-e^{-(E-\delta_{np})/T}},
\label{expf}
\ee
where $\delta_{np} = \lambda_{np} + M_{np}$, adding up the difference between
neutron and proton chemical potentials in the parent nucleus $\lambda_{np} =  \lambda_{n} -  \lambda_{p}$ and the neutron-proton mass
splitting $M_{np} = 1.293$ MeV. The latter is neglected in the present calculations as the nuclear structure part uses a common nucleon mass for protons and neutrons. The response to the conjugate operators $\tau_{\pm}$ is computed in one procedure, accounting for important correlations between the two channels.
% at the FT-pnRRPA level. 
The resulting spectral functions are located at positive and negative frequencies, and the reference energy  $\delta_{np}$ sets a boundary between them. 

%As the functions $S(\omega)$ and ${\tilde S}(\omega)$ are formally singular, for representation purposes a finite value of the imaginary part of the energy %variable (smearing parameter) $\Delta$ is used. It provides a smooth strength distribution, because the Dirac delta function is difficult to visualize, but %preserves the integrals under the spectral peaks as well as the physical values of the transition probabilities, which do not depend on the value of $%\Delta$. 

%EC rate:

Based on the results of Ref. \cite{LitvinovaRobinWibowo2020} for the $\beta^-$-decay, we expect a similar amount of contribution from the FF transitions to the EC rates. While the FF transitions are known to contribute significantly in the $N \sim 50$ region during core collapse, we confine the present calculation to the allowed GT$^{+}$ channel to transparently isolate the effect of thermal detailed-balance enhancement.
%However, here, for illustration purposes, we confine ourselves to the GT$^{+}$ contribution which dominates in the zero momentum transfer limit, where 
The common prescription to the EC rate is the following double integral \cite{Langanke2001,Dzhioev2010}:
\bea
\lambda_{A,Z}(\mu_e,T) = \frac{g_A^2\ {\ln2}}{K} \int\limits_{1}^{\infty}d\varepsilon_e \varepsilon_e p_e S_e(\varepsilon_e,\mu_e,T) F(A,Z,\varepsilon_e)\times\nonumber\\
\times\int\limits_{-\infty}^{\varepsilon_e}dE(\varepsilon_e - E)^2S_{(GT_+)}(E,T), \ \ \ \ \ \ \ \ S_e(\varepsilon_e,\mu_e,T)  = \frac{1}{1 + {\exp}\Bigl(\frac{\varepsilon_e - \mu_e}{T}\Bigr)}
\label{rate}
\eea
where energies are in the units of electron mass $m_e$, $p_e^2 = \varepsilon_e^2 -1$, and $F(A,Z,\varepsilon_e)$ is the Fermi function \cite{Langanke2001}. The values $K = 6163.4$ s and $g_A = 1.27$ are adopted for the pre-integral constants.
The use of the bare value of $g_A$ is justified by our previous calculations of beta decay rates, for instance, in Refs. \cite{RobinLitvinova2018,LitvinovaRobinWibowo2020}. 
%The function $S_e$ reads:
%with $\Delta S_{ep} = S_e - S_p$, the Fermi-Dirac distribution for electrons $S_e$
%\be
%S_e(\varepsilon_e,\mu_e,T)  = \frac{1}{1 + \text{exp}\Bigl(\frac{\varepsilon_e - \mu_e}{T}\Bigr)}
%\ee
%%
%
%\vspace{-0.3cm}
\begin{figure}[htb]
\centerline{%
\includegraphics[width=10.4cm]{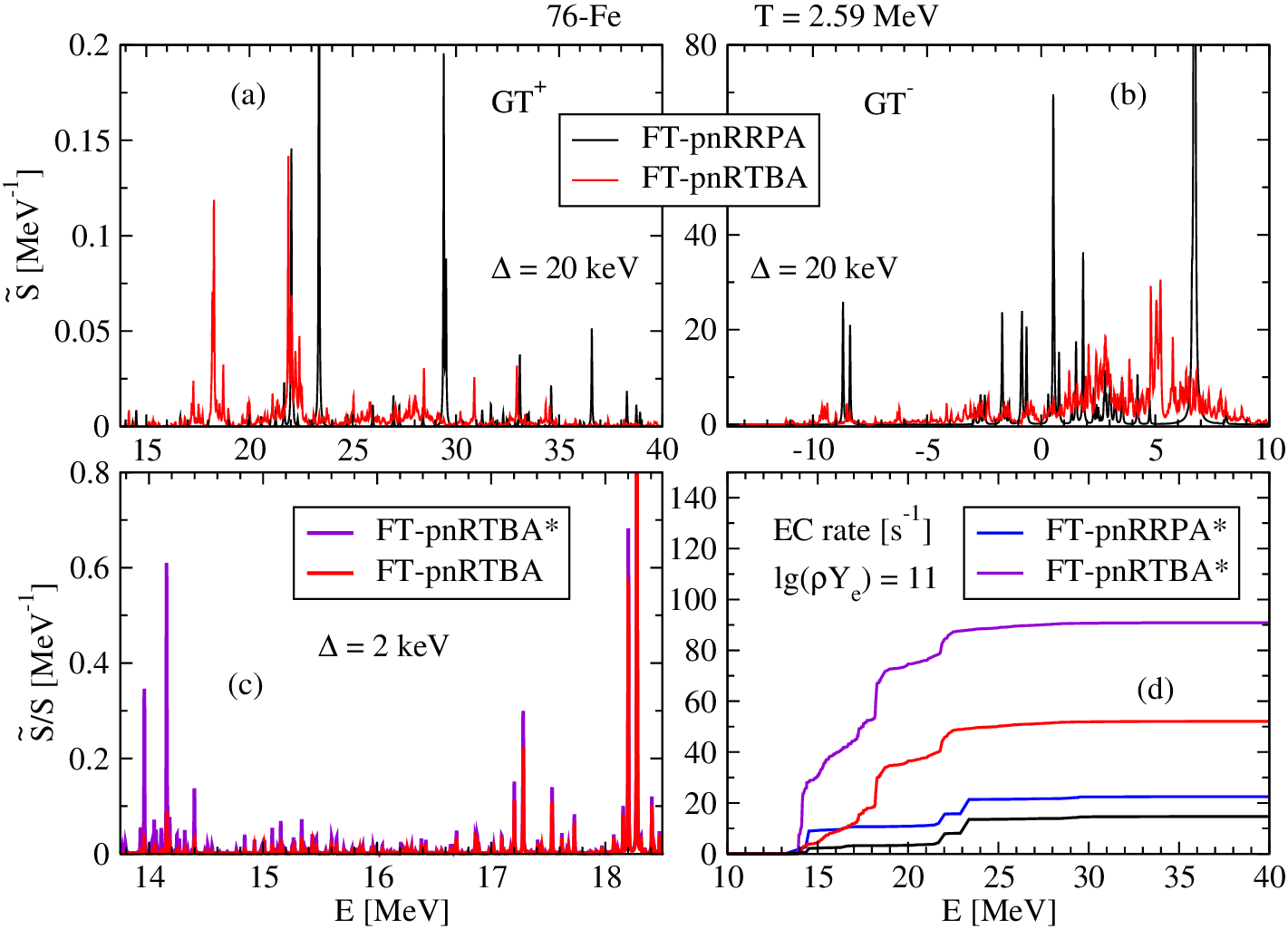}}
\caption{GT$^{+}$ (a) and GT$^{-}$ (b) FT-pnRRPA and FT-pnRTBA ${\tilde S}(E,T)$ strength distributions for the neutron-rich $^{76}$Fe at $T = 2.59$ MeV obtained with $\Delta$ = 0.02 MeV smearing parameter. ${\tilde S}(E,T)$ (FT-pnRTBA) vs ${S}(E,T)$ (FT-pnRTBA$^{\ast}$) strength distributions calculated with $\Delta$ = 0.002 MeV (c). Running sums for the EC rates for the electron density lg$(\rho Y_e)$ = 11 with (FT-pnRRPA$^{\ast}$ and FT-pnRTBA$^{\ast}$) and without (FT-pnRRPA and FT-pnRTBA) the exponential factor (d).}
\label{76fe}
\end{figure}
%
%\vspace{-1cm}
%
A general observation is that the multiplier $1/(1-e^{-(E-\delta_{np})/T})$ in Eq.~(\ref{Strength})
deviates noticeably from unity only within a few $T$ of $\delta_{np}$: for $E-\delta_{np}\gg T$ it approaches unity, while for $E-\delta_{np}\ll -T$ it suppresses the strength exponentially.
In many of the preceding studies of the GT$^+$ transitions and EC rates, there are no significant physical transitions in this window, so that the influence of the exponential factor, which is singular at $E=\delta_{np}$, is not well expressed. This was the case in Ref.~\cite{Litvinova2021b}, where $T\leq 2$ MeV was considered: the factor was included in the EC rates, but its effect was not examined separately.
However, at higher temperatures, still compatible with the CCSN trajectories, this factor becomes important in neutron-rich nuclei, where the GT$^+$ strength is Pauli-blocked at $T=0$ and the thermally unblocked transitions accumulate close to $\delta_{np}$. As shown below, it can enhance the EC rates significantly. Below we consider 
two neutron-rich nuclei with large negative $Q_{\beta}^+$-values $\sim -(21- 23)$ MeV \cite{FRDM2012}. 

An illustration is given in Fig. \ref{76fe} for the case of $^{76}$Fe at $T = 2.59$ MeV. Panels (a,b) show the bare FT GT$^{+}$ (a) and GT$^{-}$ strength distributions to assess the overall relationship between the two branches. As expected for such a neutron-rich system, GT$^{-}$ strongly dominates. A significant fragmentation is caused jointly by the qPVC and thermal unblocking. Panel (c) focuses on the fragmented FT-pnRTBA strength, which is compared with FT-pnRTBA$^{\ast}$ containing the exponential factor (\ref{expf}). A smaller smearing parameter is used to resolve close peaks. A large amplification of the peaks with the energies $E \approx \delta_{np} \approx 13.75$ MeV is visible. The propagation of this effect to the EC rates plotted in the form of running sums over the nuclear excitation energy is shown in panel (d). Three main observations follow: (i) the qPVC effects included in FT-pnRTBA are important and enhance the EC rates significantly as compared to FT-pnRRPA; (ii) these effects are further amplified by the exponential factor because fragmentation pushes the states to the GT$^{+}$-GT$^{-}$ borderline where this factor is singular; (iii) the saturation point is quite high, so that excitations up to 25-30 MeV continue to contribute, in contrast to nuclei with a moderate neutron excess, where there is typically a single transition dominating the EC rates. %\cite{Raduta2017}). 

%\vspace{-0.2cm}
\begin{figure}[htb]
\centerline{%
\includegraphics[width=10.4cm]{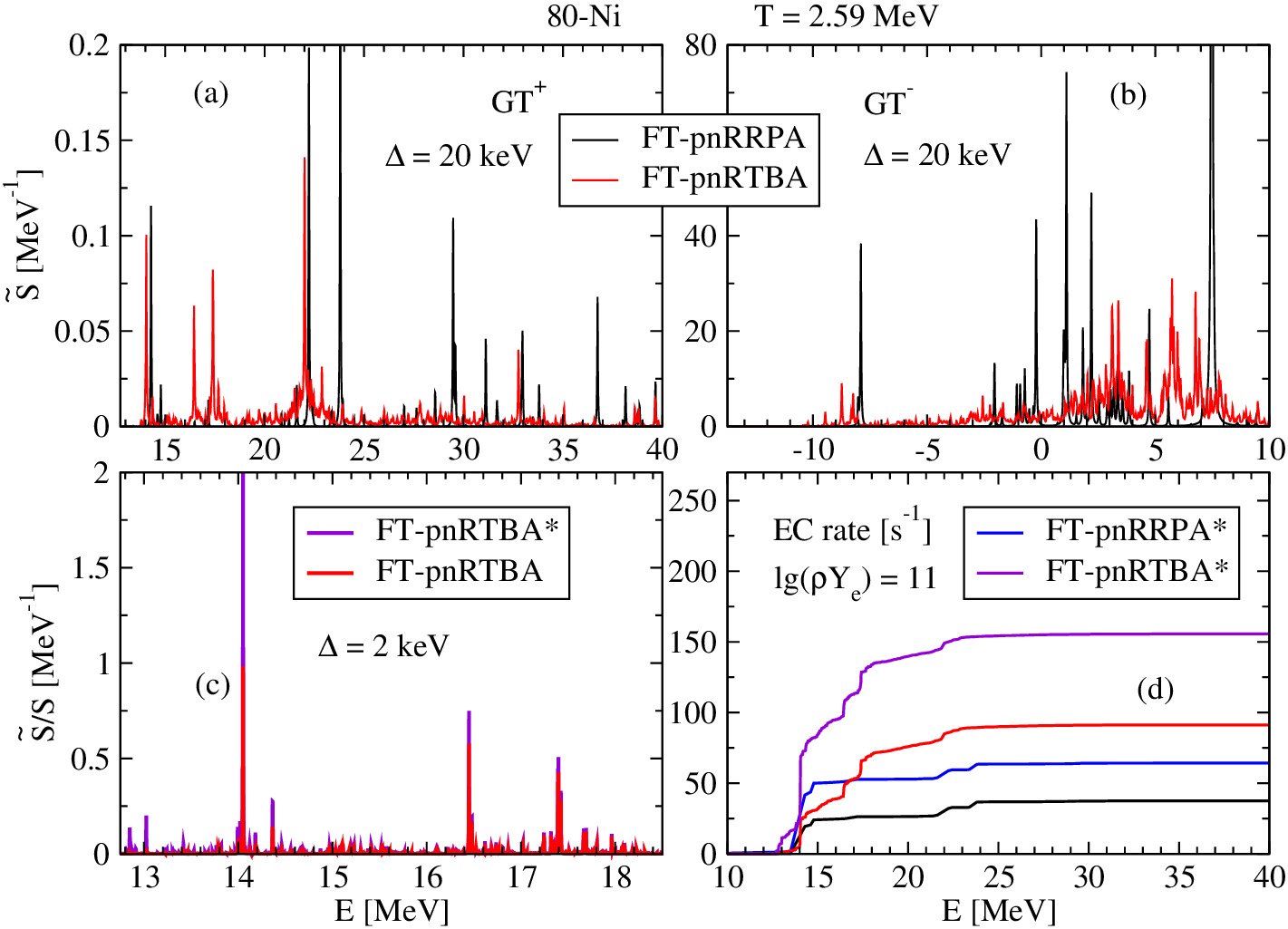}}
\caption{Same as in Fig. \ref{76fe} but for $^{80}$Ni.}
\label{80Ni}
\end{figure}
%\vspace{-0.3cm}

Note that the lower integration limit $-\infty$ in Eq.~(\ref{rate}) is set to $\delta_{np}$. Below $\delta_{np}$, Eq.~(\ref{Strength}) gives GT$^+$ de-excitations of thermally excited states, i.e., back-resonances \cite{Fuller1980,Fuller1982}. Canonically, these are determined by the GT$^-$ strength of the daughter nucleus and the free-energy difference between the daughter and parent nuclei, as in shell-model calculations, where they are included by summing over the parent states and back-resonances with consistent partition functions \cite{MartinezPinedo1999,Giraud2022a}. The grand-canonical treatment replaces them by the parent GT$^-$ strength, to which the de-excitation branch is exponentially sensitive. In this case, we obtained a $\sim2$-order-of-magnitude EC rate increase from this branch, which is likely an overestimation.
A possibility is a separate finite-temperature calculation for the daughter odd-odd nucleus, which is left for future work. The same caveat possibly applies to the grand-canonical FT-QRPA of Ref.~\cite{Ravlic2025}, where de-excitations were found to dominate the EC rates of $^{78}$Ni. 

The case of $^{80}$Ni displayed in Fig. \ref{80Ni} is slightly different from that of $^{76}$Fe. While in $^{76}$Fe there is a group of relatively weak FT-pnRTBA states close to the threshold value $\delta_{np} \approx 13.75$ MeV, in $^{80}$Ni there is a strong state near $\delta_{np} \approx 12.62$ MeV. Multiplying by the exponential factor singular at $\delta_{np}$ strongly amplifies the excitation probability of this state, which further translates to the EC rate.
This kind of situation is expected generally when the temperature is sufficiently high, the $Q^+_{\beta}$ value is large and negative, and the effects beyond thermal QRPA are included in the response function calculation. We note that, within the microscopic theory, the observed enhancement has a similar mechanism to that of the phenomenon in the gamma SFs known as "Oslo upbend" \cite{VoinovAlginAgvaanluvsanEtAl2004}. 

\section{$\beta$-delayed gamma transitions and PDR*}

\begin{wrapfigure}{r}{0.36\textwidth}
\begin{center}
\vspace{-0.6cm}
\includegraphics[scale=0.22]{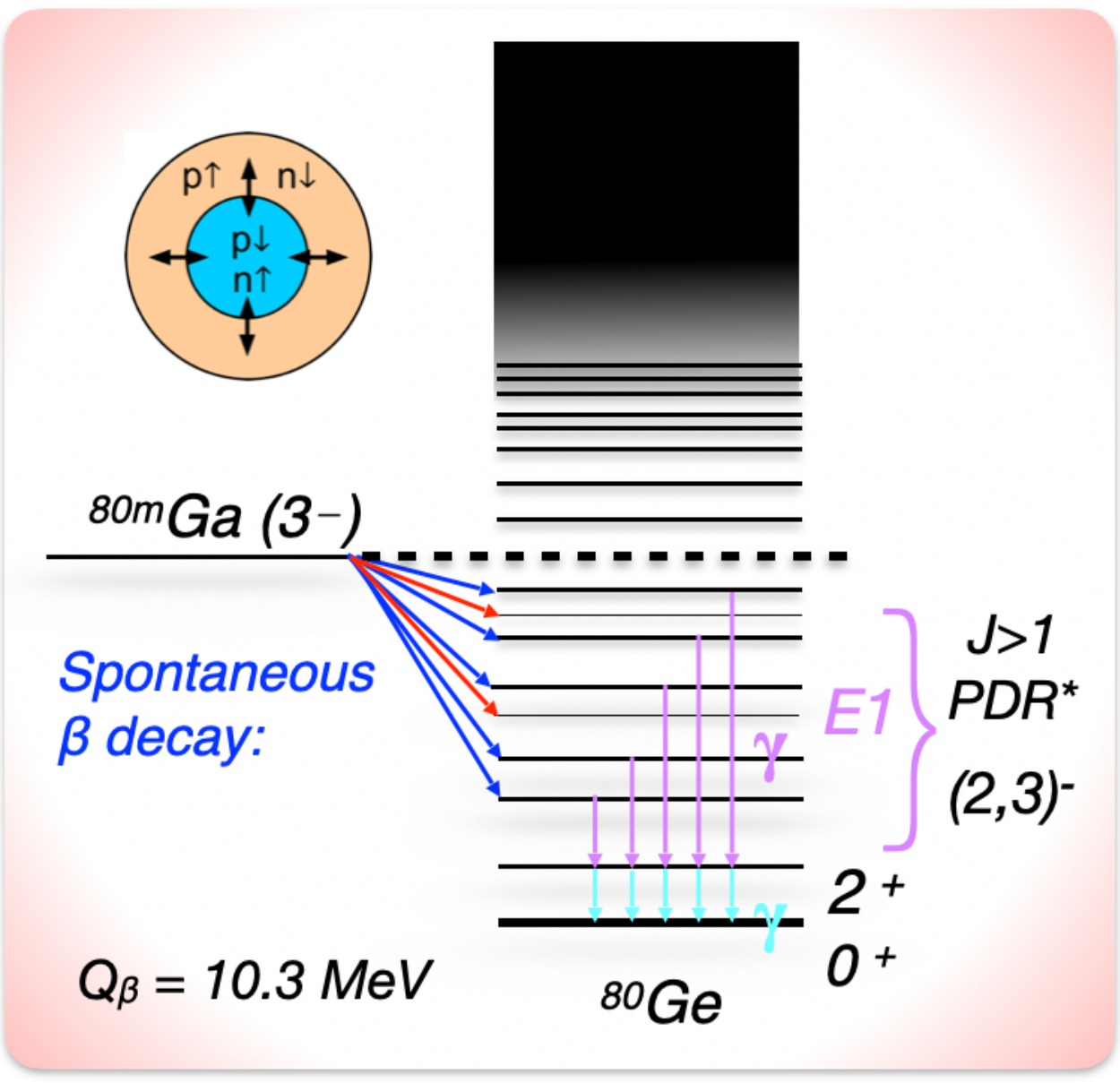}
\end{center}
\vspace{-0.6cm}
\caption{Schematic of the beta delayed gamma emission of $^{80m}$Ga-$^{80}$Ge \cite{Li2026}.}
\vspace{-0.2cm}
\label{80Ge}%
\end{wrapfigure}

Recently, RNFT was applied to a microscopic interpretation of the newly observed (J$>$1) components of the pygmy dipole resonance (PDR) in a neutron-rich nucleus, identifying a prominent excitation built on the $2^+_1$ state as a resonant mode with pronounced octupole character and neutron-skin oscillation \cite{Li2026}. 
In the experiment performed at the ALTO facility (IJCLab, Orsay), 
$^{80}$Ga was produced by photofission of uranium. The $^{80}$Ga $3^-$ isomer's
 $\beta$-decay branch with half-life $T_{1/2} = 1.57$ s was separated from that of the $6^-$ ground state
via spectroscopic analysis of the populated excited states of $^{80}$Ge 
within the $Q_\beta = 10.31$ MeV energy window \cite{Li2025a,Li2025b}.
%decays into 
% whose neutron
%threshold is $S_n = 8.08$ MeV. 
The-$\gamma$ rays were detected with high-purity germanium 
detectors and the PARIS phoswich array with $\beta$-tagging and neutron-$\gamma$ separation by time of flight. Gating on the
$2^+_1 \to 0^+$ 659 keV-transition revealed two states at 7.84 and 8.00 MeV,
just below the neutron separation energy $S_n = 8.08$ MeV, which decay predominantly to the $2^+_1$ state. Their feeding
from the $3^-$ $^{80}$Ga isomer and the predominant electric dipole (E1) multipolarity of the decay enabled constraining their
spin-parities to $J^\pi = (2,3)^-$. The scheme of this process is shown in Fig. \ref{80Ge}.

The interpretation was obtained within the relativistic EOM approach at the
REOM$^3$ level, which includes correlations between up to $6q$
organized in $2q\otimes 2phonon$ configurations. Transitions between excited states were computed by contracting
the recoupled transition densities of the $2^+_1$ state and the
$(1,2,3)^-$ states with the E1 matrix elements in the leading approximation \cite{Bertulani1999,Suhonen2007}. 
The obtained $E1$ strength-function triplet from the $2^+_1$ state below 10 MeV turned out to be
dominated by the $3^-$ channel, while the total intrinsic strength is comparable to the
ground-state-based $1^-$ strength. The theoretical $3^-$ states at
8.33 and 8.43 MeV were interpreted as the observed resonant states. Their transition
densities show a predominantly isoscalar, octupole-type character, evolving toward a neutron-skin oscillation at higher energies. 
The
$1^-$ channel instead acquires an increasing admixture of the isovector GDR.
The observed states are thus identified as $J>1$ components of the PDR built on the
$2^+_1$ state, dubbed PDR$^\ast(2^+_1)$ and represented by the $J^{\pi} = (1,2,3)^{-}$ multiplet.
Details can be found in Ref. \cite{Li2026}.

PDR$^\ast(2^+_1)$ with spin composition and strength differing from those of the ground-state PDR is in tension with the Brink-Axel hypothesis. In radiative neutron capture, the $\gamma$ cascades from the compound nucleus proceed through transitions between excited states, whose strength functions are commonly obtained from the ground-state response by assuming this hypothesis. The $J>1$ components of the PDR may therefore affect the $(n,\gamma)$ and $(\gamma,n)$ rates relevant for the r-process nucleosynthesis in neutron star mergers. The finite-temperature response considered in Section \ref{FT-pnRTBA}, which describes the strength built on the compound nucleus statistically, includes such transitions on average. The approach to transitions between individual excited states thus provides an alternative state-by-state microscopic description, and its impact on r-process reaction rates and abundances remains to be quantified.

\section{Summary}
We reviewed recent progress of the relativistic nuclear response theory in describing nuclear excitation spectra relevant for astrophysics. The approach is formulated as the Bethe-Salpeter-Dyson equation with dynamical kernels organized around the emergent quasiparticle-vibration coupling power counting. This provides a systematically improvable hierarchy of approximations to nuclear response beyond QRPA, which refines spectroscopic accuracy with increasing configuration complexity. The finite-temperature extensions of the response theory are outlined, with emphasis on the charge-exchange GT$^+$ response in hot neutron-rich nuclei. In particular, the qPVC effects on the GT$^+$ strength and electron capture rates in neutron-rich nuclei around $^{78}$Ni are shown to be significantly enhanced by the thermal unblocking and detailed balance at high temperatures. Finally, the theory of transitions between excited states is applied to the recently observed multicomponent pygmy dipole resonance built on a low-lying $2^+_1$ excited state of a neutron-rich nucleus, whose implications for radiative rates in stellar nucleosynthesis remain to be explored.

\section*{Acknowledgements} Enlightening discussions with A. Fantina, F. Gulminelli, M. Spieker, R. Li, and M. Harakeh are gratefully acknowledged. This work was partly supported by the US-NSF grant PHY-2515056 and the GANIL Visiting Scientist program.

\bibliography{BibliographyNov2026}

@Article{LitvinovaRingTselyaev2008,
  author   = {Litvinova, E. and Ring, P. and Tselyaev, V.},
  title    = {Relativistic quasiparticle time blocking approximation: Dipole response of open-shell nuclei},
  journal  = {Physical Review C},
  year     = {2008},
  volume   = {78},
  number   = {1},
  pages    = {014312},
}

@Article{EndresLitvinovaSavranEtAl2010,
  author    = {Endres, J. and Litvinova, E. and Savran, D. and Butler, P. A. and Harakeh, M. N. and Harissopulos, S. and Herzberg, R.-D. and Kr\"ucken, R. and Lagoyannis, A. and Pietralla, N. and Ponomarev, V. Yu. and Popescu, L. and Ring, P. and Scheck, M. and Sonnabend, K. and Stoica, V. I. and W\"ortche, H. J. and Zilges, A.},
  title     = {Isospin Character of the Pygmy Dipole Resonance in $^{124}\mathrm{Sn}$},
  journal   = {Physical Review Letters},
  year      = {2010},
  volume    = {105},
  pages     = {212503},
  month     = {Nov},
  doi       = {10.1103/PhysRevLett.105.212503},
  issue     = {21},
  numpages  = {4},
  publisher = {American Physical Society},
}

@Article{LitvinovaRingTselyaevEtAl2009,
  author    = {Litvinova, E. and Ring, P. and Tselyaev, V. and Langanke, K.},
  journal   = {Physical Review C},
  title     = {{Relativistic quasiparticle time blocking approximation. II. Pygmy dipole resonance in neutron-rich nuclei}},
  year      = {2009},
  month     = {May},
  pages     = {054312},
  volume    = {79},
  doi       = {10.1103/PhysRevC.79.054312},
  issue     = {5},
  numpages  = {12},
  publisher = {American Physical Society},
  url       = {http://link.aps.org/doi/10.1103/PhysRevC.79.054312},
}

@Article{PaarVretenarKhanEtAl2007,
  author   = {Nils Paar and Dario Vretenar and Elias Khan and Gianluca Col\'o},
  journal  = {Reports on Progress in Physics},
  title    = {Exotic modes of excitation in atomic nuclei far from stability},
  year     = {2007},
  number   = {5},
  pages    = {691},
  volume   = {70},
}

@Article{BertschBortignonBroglia1983,
  author    = {Bertsch, GF and Bortignon, PF and Broglia, RA},
  title     = {Damping of nuclear excitations},
  journal   = {Reviews of Modern Physics},
  year      = {1983},
  volume    = {55},
  number    = {1},
  pages     = {287},
  publisher = {APS},
}

@Article{BortignonBrogliaBesEtAl1977,
  author    = {Bortignon, Pier F and Broglia, RA and Bes, DR and Liotta, Ri},
  title     = {Nuclear field theory},
  journal   = {Physics Reports},
  year      = {1977},
  volume    = {30},
  number    = {4},
  pages     = {305--360},
  publisher = {Elsevier},
}

@Book{Soloviev1992,
  title        = {Theory of Atomic Nuclei: Quasiparticles and Phonons},
  publisher    = {Institute of Physics Publishing},
  year         = {1992},
  author       = {Soloviev, V.G.},
  howpublished = {IOP Bristol and Philadelphia, 1992},
}

@Article{PapakonstantinouRoth2009,
  author    = {Papakonstantinou, P and Roth, R},
  journal   = {Physics Letters B},
  title     = {Second random phase approximation and renormalized realistic interactions},
  year      = {2009},
  number    = {3},
  pages     = {356--360},
  volume    = {671},
  publisher = {Elsevier},
}

@Article{Schuck1976,
  author    = {Schuck, P},
  journal   = {Zeitschrift f\"ur Physik A},
  title     = {{Mode coupling theory for the description of two particle-two hole states of 208-Pb}},
  year      = {1976},
  number    = {1},
  pages     = {31--40},
  volume    = {279},
  publisher = {Springer},
}

@Article{VretenarAfanasjevLalazissisEtAl2005,
  author    = {Vretenar, Dario and Afanasjev, A V and Lalazissis, G A and Ring, P},
  journal   = {Physics Reports},
  title     = {{Relativistic Hartree--Bogoliubov theory: static and dynamic aspects of exotic nuclear structure}},
  year      = {2005},
  number    = {3},
  pages     = {101--259},
  volume    = {409},
  publisher = {Elsevier},
}

@Article{LitvinovaRingTselyaev2013,
  author  = {Litvinova, Elena and Ring, Peter and Tselyaev, Victor},
  title   = {Relativistic two-phonon model for the low-energy nuclear response},
  journal = {Physical Review C},
  year    = {2013},
  volume  = {88},
  number  = {4},
  pages   = {044320},
}

@Article{LitvinovaLoensLangankeEtAl2009,
  author    = {Litvinova, E and Loens, HP and Langanke, K and Martinez-Pinedo, G and Rauscher, T and Ring, P and Thielemann, F-K and Tselyaev, V},
  title     = {Low-lying dipole response in the relativistic quasiparticle time blocking approximation and its influence on neutron capture cross sections},
  journal   = {Nuclear Physics},
  year      = {2009},
  volume    = {A823},
  number    = {1},
  pages     = {26--37},
  publisher = {Elsevier},
}

@Article{RobinLitvinova2016,
  author  = {Robin, Caroline and Litvinova, Elena},
  title   = {Nuclear response theory for spin-isospin excitations in a relativistic quasiparticle-phonon coupling framework},
  journal = {European Physical Journal A},
  year    = {2016},
  volume  = {52},
  pages   = {205},
}

@Article{MumpowerSurmanMcLaughlinEtAl2016,
  author    = {Mumpower, M. R. and Surman, R. and McLaughlin, G. C. and Aprahamian, A.},
  journal   = {Progress in Particle and Nuclear Physics},
  title     = {The impact of individual nuclear properties on r-process nucleosynthesis},
  year      = {2016},
  pages     = {86--126},
  volume    = {86},
  publisher = {Elsevier},
}

@Book{BohrMottelson1969,
  title     = {Nuclear structure},
  publisher = {World Scientific},
  year      = {1969},
  author    = {Bohr, Aage and Mottelson, Ben R},
  volume    = {1},
}

@Book{BohrMottelson1975,
  title     = {Nuclear structure},
  publisher = {Benjamin, New York},
  year      = {1975},
  author    = {Bohr, Aage and Mottelson, Ben R},
  volume    = {2},
}

@Article{LiangVanGiaiMengEtAl2008,
  author    = {Liang, Haozhao and Van Giai, Nguyen and Meng, Jie},
  title     = {Spin-isospin resonances: A self-consistent covariant description},
  journal   = {Physical Review Letters},
  year      = {2008},
  volume    = {101},
  number    = {12},
  pages     = {122502},
  publisher = {APS},
}

@Article{LiangZhaoRingEtAl2012,
  author    = {Liang, Haozhao and Zhao, Pengwei and Ring, Peter and Roca-Maza, Xavier and Meng, Jie and others},
  title     = {Localized form of Fock terms in nuclear covariant density functional theory},
  journal   = {Physical Review C},
  year      = {2012},
  volume    = {86},
  number    = {2},
  pages     = {021302},
  publisher = {APS},
}

@Article{LongVanGiaiMeng2006,
  author    = {Long, Wen-Hui and Van Giai, Nguyen and Meng, Jie},
  title     = {Density-dependent relativistic Hartree--Fock approach},
  journal   = {Physics Letters B},
  year      = {2006},
  volume    = {640},
  number    = {4},
  pages     = {150--154},
  publisher = {Elsevier},
}

@Article{VoinovAlginAgvaanluvsanEtAl2004,
  author    = {Voinov, A and Algin, E and Agvaanluvsan, U and Belgya, T and Chankova, R and Guttormsen, M and Mitchell, GE and Rekstad, J and Schiller, A and Siem, S},
  title     = {Large enhancement of radiative strength for soft transitions in the quasicontinuum},
  journal   = {Physical Review Letters},
  year      = {2004},
  volume    = {93},
  number    = {14},
  pages     = {142504},
  publisher = {APS},
}

@Article{LitvinovaBelov2013,
  author    = {Litvinova, Elena and Belov, Nikolay},
  title     = {Low-energy limit of the radiative dipole strength in nuclei},
  journal   = {Physical Review C},
  year      = {2013},
  volume    = {88},
  number    = {3},
  pages     = {031302},
  publisher = {APS},
}

@Article{PaarNiksicVretenarEtAl2004a,
  author        = {Paar, N. and Nik{\v{s}}i{\'c}, T. and Vretenar, D. and Ring, P.},
  title         = {{Quasiparticle random phase approximation based on the relativistic Hartree-Bogolyubov model. 2. Nuclear spin and isospin excitations}},
  journal       = {Physical Review C},
  year          = {2004},
  volume        = {69},
  pages         = {054303},
  archiveprefix = {arXiv},
  doi           = {10.1103/PhysRevC.69.054303},
  primaryclass  = {nucl-th},
}

@Book{RingSchuck1980,
  title     = {The Nuclear Many-Body Problem},
  publisher = {Springer-Verlag Berlin Heidelberg},
  year      = {1980},
  author    = {Peter Ring and Peter Schuck},
}

@Manual{a,
  title = {ENSDF Database, www.nndc.bnl.gov/ensdf/},
}

@Article{SchuckTohyama2016,
  author       = {Schuck, P. and Tohyama, M.},
  title        = {{Self-consistent RPA and the time-dependent density matrix approach}},
  journal      = {European Physical Journal A},
  year         = {2016},
  volume       = {52},
  number       = {10},
  pages        = {307},
  doi          = {10.1140/epja/i2016-16307-7},
  slaccitation = {%%CITATION = EPHJA,A52,307;%%},
}

@Article{AdachiSchuck1989,
  author  = {Adachi, S. and Schuck, P.},
  title   = {{Landau's collision term in the memory function approach to the nuclear response function and the spreading width of giant resonances}},
  journal = {Nuclear Physics},
  year    = {1989},
  volume  = {A496},
  pages   = {485},
}

@Article{DukelskyRoepkeSchuck1998,
  author       = {Dukelsky, J. and R\"opke, G. and Schuck, P.},
  title        = {{Generalized Brückner-Hartree-Fock theory and self-consistent RPA}},
  journal      = {Nuclear Physics},
  year         = {1998},
  volume       = {A628},
  pages        = {17-40},
  doi          = {10.1016/S0375-9474(97)00606-4},
  slaccitation = {%%CITATION = NUPHA,A628,17;%%},
}

@Article{Lalazissis1997,
  author  = {Lalazissis, G A and K{\"o}nig, J and Ring, P.},
  journal = {Physical Review C},
  title   = {New parametrization for the Lagrangian density of relativistic mean field theory},
  year    = {1997},
  pages   = {540},
  volume  = {55},
}

@Article{Dzhioev2010,
  author    = {Dzhioev, Alan A and Vdovin, AI and Ponomarev, V Yu and Wambach, J and Langanke, K and Mart{\'\i}nez-Pinedo, G},
  journal   = {Physical Review C},
  title     = {{Gamow-Teller strength distributions at finite temperatures and electron capture in stellar environments}},
  year      = {2010},
  number    = {1},
  pages     = {015804},
  volume    = {81},
  publisher = {APS},
}

@Article{Langanke2001,
  author    = {Langanke, Karlheinz and Mart{\'\i}nez-Pinedo, G},
  title     = {Rate tables for the weak processes of pf-shell nuclei in stellar environments},
  journal   = {Atomic Data and Nuclear Data Tables},
  year      = {2001},
  volume    = {79},
  number    = {1},
  pages     = {1--46},
  publisher = {Elsevier},
}

@Article{RobinLitvinova2018,
  author  = {Robin, Caroline and Litvinova, Elena},
  title   = {{Coupling charge-exchange vibrations to nucleons in a relativistic framework: effect on Gamow-Teller transitions and beta-decay half-lives}},
  journal = {Physical Review C},
  year    = {2018},
  volume  = {98},
  pages   = {051301(R)},
}

@Article{Behrens1971,
  author       = {Behrens, H. and B\"uhring, W.},
  title        = {{Nuclear beta decay}},
  journal      = {Nuclear Physics},
  year         = {1971},
  volume       = {A162},
  pages        = {111-144},
  doi          = {10.1016/0375-9474(71)90489-1},
  slaccitation = {%%CITATION = NUPHA,A162,111;%%},
}

@Article{Dzhioev2015,
  author  = {Dzhioev, Alan A. and Vdovin, A. I. and Wambach, J.},
  title   = {{Neutrino absorption by hot nuclei in supernova environments}},
  journal = {Physical Review C},
  year    = {2015},
  volume  = {92},
  number  = {4},
  pages   = {045804},
  doi     = {10.1103/PhysRevC.92.045804},
}

@Article{Fuller1982,
  author       = {Fuller, George M. and Fowler, William A. and Newman, Michael J.},
  title        = {{Stellar Weak Interaction Rates for Intermediate Mass Nuclei. 2. A = 21 to A = 60}},
  journal      = {Astrophysical Journal},
  year         = {1982},
  volume       = {252},
  pages        = {715-740},
  doi          = {10.1086/159597},
  reportnumber = {OAP-620},
  slaccitation = {%%CITATION = ASJOA,252,715;%%},
}

@Article{Fuller1980,
  author       = {Fuller, G. M. and Fowler, W. A. and Newman, M. J.},
  title        = {{Stellar weak-interaction rates for sd-shell nuclei. I - Nuclear matrix element systematics with application to Al-26 and selected nuclei of importance to the supernova problem}},
  journal      = {The Astrophysical Journal Supplement Series},
  year         = {1980},
  volume       = {42},
  pages        = {447-473},
  doi          = {10.1086/190657},
  slaccitation = {%%CITATION = APJSA,142,447;%%},
}

@Article{Robin2019,
  author       = {Robin, Caroline and Litvinova, Elena},
  title        = {{Time-reversed particle-vibration loops and nuclear Gamow-Teller response}},
  journal      = {Physical Review Letters},
  year         = {2019},
  volume       = {123},
  pages        = {202501},
  slaccitation = {%%CITATION = ARXIV:1903.09182;%%},
}

@Article{Broglia1976,
  author       = {Broglia, R. A. and Bortignon, P. F.},
  journal      = {Physics Letters},
  title        = {{Alpha-Vibrations}},
  year         = {1976},
  pages        = {221-224},
  volume       = {B65},
  doi          = {10.1016/0370-2693(76)90167-2},
  slaccitation = {%%CITATION = PHLTA,65B,221;%%},
}

@Article{Danielewicz1994,
  author       = {Danielewicz, P. and Schuck, P.},
  title        = {{Imaginary potentials from many-body theory}},
  journal      = {Nuclear Physics},
  year         = {1994},
  volume       = {A567},
  pages        = {78-96},
  doi          = {10.1016/0375-9474(94)90727-7},
  slaccitation = {%%CITATION = NUPHA,A567,78;%%},
}

@Article{LoIudice2012,
  author  = {Lo Iudice, N. and Ponomarev, V. Yu and Stoyanov, Ch and Sushkov, A. V. and Voronov, V. V.},
  title   = {{Low-energy nuclear spectroscopy in a microscopic multiphonon approach}},
  journal = {Journal of Physics},
  year    = {2012},
  volume  = {G39},
  number  = {4},
  pages   = {043101},
  doi     = {10.1088/0954-3899/39/4/043101},
}

@Article{Ponomarev1999,
  author       = {Ponomarev, V. {\relax Yu}.},
  journal      = {Nuclear Physics},
  title        = {{Microscopic studies of two-phonon giant resonances}},
  year         = {1999},
  pages        = {243-247},
  volume       = {A649},
  doi          = {10.1016/S0375-9474(99)00068-8},
  slaccitation = {%%CITATION = NUPHA,A649,243;%%},
}

@Article{Bertulani1999,
  author        = {Bertulani, C. A. and Ponomarev, V. {\relax Yu}.},
  journal       = {Physics Reports},
  title         = {{Microscopic studies on two phonon giant resonances}},
  year          = {1999},
  pages         = {139-251},
  volume        = {321},
  archiveprefix = {arXiv},
  doi           = {10.1016/S0370-1573(99)00038-1},
  eprint        = {nucl-th/9908003},
  primaryclass  = {nucl-th},
  slaccitation  = {%%CITATION = NUCL-TH/9908003;%%},
}

@Article{Savran2011,
  author       = {Savran, D. and others},
  journal      = {Physical Review C},
  title        = {{Fragmentation and systematics of the pygmy dipole resonance in the stable N=82 isotones}},
  year         = {2011},
  pages        = {024326},
  volume       = {84},
  doi          = {10.1103/PhysRevC.84.024326},
  slaccitation = {%%CITATION = ARXIV:1206.1841;%%},
}

@Article{WibowoLitvinova2019,
  author  = {Wibowo, H and Litvinova, E},
  journal = {Physical Review C},
  title   = {Nuclear dipole response in the finite-temperature relativistic time-blocking approximation},
  year    = {2019},
  pages   = {024307},
  volume  = {100},
}

@Article{LitvinovaSchuck2019,
  author       = {Litvinova, Elena and Schuck, Peter},
  title        = {{Toward an accurate strongly-coupled many-body theory within the equation of motion framework}},
  journal      = {Physical Review C},
  year         = {2019},
  volume       = {100},
  pages        = {064320},
  slaccitation = {%%CITATION = ARXIV:1908.05384;%%},
}

@Article{LitvinovaRobinWibowo2020,
  author  = {Litvinova, Elena and Robin, Caroline and Wibowo, Herlik},
  journal = {Physics Letters},
  title   = {Temperature dependence of nuclear spin-isospin response and beta decay in hot astrophysical environments},
  year    = {2020},
  pages   = {135134},
  volume  = {B800},
}

@Article{Knapp:2014xja,
  author  = {Knapp, F. and Lo Iudice, N. and Vesel\'y, P. and Andreozzi, F. and De Gregorio, G. and Porrino, A.},
  journal = {Physical Review C},
  title   = {{Dipole response in Sn-132 within a self-consistent multiphonon approach}},
  year    = {2014},
  number  = {1},
  pages   = {014310},
  volume  = {90},
  doi     = {10.1103/PhysRevC.90.014310},
}

@Article{Knapp:2015wpt,
  author  = {Knapp, F. and Lo Iudice, N. and Vesel\'y, P. and Andreozzi, F. and De Gregorio, G. and Porrino, A.},
  journal = {Physical Review C},
  title   = {{Dipole response in 208-Pb within a self-consistent multiphonon approach}},
  year    = {2015},
  pages   = {054315},
  volume  = {92},
  doi     = {10.1103/PhysRevC.92.054315},
}

@Article{LitvinovaWibowo2019,
  author  = {Litvinova, E and Wibowo,H},
  journal = {European Physical Journal},
  title   = {Nuclear response in a finite-temperature relativistic framework},
  year    = {2019},
  pages   = {223},
  volume  = {A55},
}

@Article{LitvinovaSchuck2020,
  author    = {Litvinova, Elena and Schuck, Peter},
  journal   = {Physical Review C},
  title     = {Many-body correlations in nuclear superfluidity},
  year      = {2020},
  month     = {Sep},
  pages     = {034310},
  volume    = {102},
  doi       = {10.1103/PhysRevC.102.034310},
  issue     = {3},
  numpages  = {15},
  publisher = {American Physical Society},
}

@Article{Pascal2020,
  author    = {Pascal, Aur\'elien and Giraud, Simon and Fantina, Anthea F. and Gulminelli, Francesca and Novak, J\'er\^ome and Oertel, Micaela and Raduta, Adriana R.},
  journal   = {Physical Review C},
  title     = {Impact of electron capture rates for nuclei far from stability on core-collapse supernovae},
  year      = {2020},
  month     = {Jan},
  pages     = {015803},
  volume    = {101},
  doi       = {10.1103/PhysRevC.101.015803},
  issue     = {1},
  numpages  = {14},
  publisher = {American Physical Society},
}

@Article{Raduta2017,
  author    = {Raduta, Ad. R. and Gulminelli, F. and Oertel, M.},
  journal   = {Physical Review C},
  title     = {Stellar electron capture rates on neutron-rich nuclei and their impact on stellar core collapse},
  year      = {2017},
  month     = {Feb},
  pages     = {025805},
  volume    = {95},
  doi       = {10.1103/PhysRevC.95.025805},
  issue     = {2},
  numpages  = {12},
  publisher = {American Physical Society},
}

@Article{Litvinova2023,
  author  = {Litvinova, Elena},
  journal = {Physical Review C},
  title   = {Relativistic approach to the nuclear breathing mode},
  year    = {2023},
  number  = {4},
  pages   = {L041302},
  volume  = {107},
  doi     = {10.1103/PhysRevC.107.L041302},
}

@Article{Lenske:2019ubp,
  author  = {Lenske, Horst and Tsoneva, Nadia},
  journal = {European Physical Journal A},
  title   = {{Dissolution of shell structures and the polarizability of dripline nuclei}},
  year    = {2019},
  number  = {12},
  pages   = {238},
  volume  = {55},
  doi     = {10.1140/epja/i2019-12811-6},
}

@Article{Litvinova2021b,
  author  = {Litvinova, Elena and Robin, Caroline},
  journal = {Physical Review C},
  title   = {{Impact of complex many-body correlations on electron capture in thermally excited nuclei around 78-Ni}},
  year    = {2021},
  number  = {2},
  pages   = {024326},
  volume  = {103},
  doi     = {10.1103/PhysRevC.103.024326},
}

@Article{Litvinova2023a,
  author  = {Litvinova, Elena},
  journal = {European Physical Journal A},
  title   = {On the dynamical kernels of fermionic equations of motion in strongly-correlated media},
  year    = {2023},
  number  = {12},
  pages   = {291},
  volume  = {59},
  doi     = {10.1140/epja/s10050-023-01198-y},
}

@Article{Muescher2024,
  author  = {M\"uscher, M. and others},
  journal = {Physical Review C},
  title   = {{Low-lying dipole response of Ni-64}},
  year    = {2024},
  number  = {4},
  pages   = {044318},
  volume  = {109},
  doi     = {10.1103/PhysRevC.109.044318},
}

@Article{Markova2024,
  author        = {Markova, M. and others},
  journal       = {Physical Review C},
  title         = {Systematic study of the low-lying electric dipole strength in Sn isotopes and its astrophysical implications},
  year          = {2024},
  number        = {5},
  pages         = {054311},
  volume        = {109},
  archiveprefix = {arXiv},
  doi           = {10.1103/PhysRevC.109.054311},
  primaryclass  = {nucl-ex},
}

@Article{Novak2024,
  author        = {Novak, John and Hlatshwayo, Manqoba Q. and Litvinova, Elena},
  journal       = {arXiv:2405.02255},
  title         = {Response of strongly coupled fermions on classical and quantum computers},
  year          = {2024},
  archiveprefix = {arXiv},
  eprint        = {2405.02255},
  primaryclass  = {nucl-th},
}

@Article{Langanke2021,
  author  = {Langanke, Karlheinz and Mart\'\i{}nez-Pinedo, Gabriel and Zegers, Remco},
  journal = {Reports on Progress in Physics},
  title   = {Electron capture in stars},
  year    = {2021},
  number  = {6},
  pages   = {066301},
  volume  = {84},
  doi     = {10.1088/1361-6633/abf207},
}

@Article{Tsoneva:2018ven,
  author       = {Tsoneva, N. and Spieker, M. and Lenske, H. and Zilges, A.},
  journal      = {Nuclear Physics},
  title        = {{Fine structure of the pygmy quadrupole resonance in $^{112,114}$Sn}},
  year         = {2019},
  pages        = {183--198},
  volume       = {A990},
  doi          = {10.1016/j.nuclphysa.2019.07.008},
  primaryclass = {nucl-th},
}

@Article{Li2026,
  author  = {Li, R and Litvinova, E and Harakeh, M and others},
  journal = {arXiv:2510.27125},
  title   = {Observation of the J$>$1 components of the pygmy dipole resonance in neutron-rich nuclei},
  year    = {2025},
}

@Article{Wibowo2020a,
  author  = {Wibowo, Herlik and Litvinova, Elena and Zhang, Yinu and Finelli, Paolo},
  journal = {Physical Review C},
  title   = {Temperature evolution of the nuclear shell structure and the dynamical nucleon effective mass},
  year    = {2020},
  number  = {5},
  pages   = {054321},
  volume  = {102},
  doi     = {10.1103/PhysRevC.102.054321},
}

@Article{Markova2025,
  author   = {M. Markova and P. {von Neumann-Cosel} and E. Litvinova},
  journal  = {Physics Letters B},
  title    = {Systematics of the low-energy electric dipole strength in the Sn isotopic chain},
  year     = {2025},
  issn     = {0370-2693},
  pages    = {139216},
  volume   = {860},
  doi      = {https://doi.org/10.1016/j.physletb.2024.139216},
  url      = {https://www.sciencedirect.com/science/article/pii/S0370269324007743},
}

@Article{Markova2026,
  author        = {Markova, M. and others},
  journal       = {Physical Review C},
  title         = {{Exploring the statistical properties of the neutron-deficient In-109 isotope with the Oslo method}},
  year          = {2026},
  number        = {4},
  pages         = {044310},
  volume        = {113},
  archiveprefix = {arXiv},
  doi           = {10.1103/qrvh-s12k},
  eprint        = {2511.20206},
  primaryclass  = {nucl-ex},
}

@Article{Afanasjev2026,
  author        = {Afanasjev, A. V. and Litvinova, E. and Osei, B.},
  journal       = {Physical Review C},
  title         = {Basis truncation, statistical errors, and systematic uncertainties in relativistic approaches to the nuclear response},
  year          = {2026},
  number        = {1},
  pages         = {014310},
  volume        = {114},
  archiveprefix = {arXiv},
  doi           = {10.1103/l5md-8gql},
  eprint        = {2512.23125},
  primaryclass  = {nucl-th},
}

@Article{Kelly2026a,
  author        = {Kelly, B. and Spieker, M. and Baby, L. T. and Baker, S. and Conley, A. L. and Houlihan, D. and Kemper, K. W. and Litvinova, E. and Tsoneva, N. and Volya, A.},
  journal       = {Physical Review C},
  title         = {{Detailed experimental study of excited states in Ti-50 via the (d,p) and (d,p{\ensuremath{\gamma}}) reactions}},
  year          = {2026},
  number        = {3},
  pages         = {034330},
  volume        = {114},
  archiveprefix = {arXiv},
  doi           = {10.1103/318y-r5dz},
  eprint        = {2609.09412},
  primaryclass  = {nucl-ex},
}

@Article{Kelly2026,
  author        = {Kelly, B. and others},
  journal       = {Physical Review Letters},
  title         = {{Detailed View at Magnetic Dipole Strengths: The Case of Semimagic 50-Ti}},
  year          = {2026},
  number        = {8},
  pages         = {082502},
  volume        = {136},
  archiveprefix = {arXiv},
  doi           = {10.1103/82y9-svrd},
  eprint        = {2609.10843},
  primaryclass  = {nucl-ex},
}

@Article{MartinezPinedo2023,
  author  = {Mart{\'i}nez-Pinedo, Gabriel and Langanke, Karlheinz},
  journal = {The European Physical Journal A},
  title   = {Nuclear quests for the r-process},
  year    = {2023},
  pages   = {67},
  volume  = {59},
  doi     = {10.1140/epja/s10050-023-00987-9},
}

@Article{LitvinovaWibowo2018,
  author  = {Litvinova, E and Wibowo, H},
  journal = {Physical Review Letters},
  title   = {Finite-Temperature Relativistic Nuclear Field Theory: An Application to the Dipole Response},
  year    = {2018},
  pages   = {082501},
  volume  = {121},
}

@Article{Ravlic2025,
  author        = {Ravli{\'c}, A. and Ney, E. M. and Engel, J. and Paar, N.},
  journal       = {European Physical Journal A},
  title         = {Elucidating the finite temperature quasiparticle random phase approximation},
  year          = {2025},
  number        = {2},
  pages         = {37},
  volume        = {61},
  archiveprefix = {arXiv},
  doi           = {10.1140/epja/s10050-025-01502-y},
  eprint        = {2209.10009},
  primaryclass  = {nucl-th},
}

@Article{MartinezPinedo1999,
  author  = {Mart\'{\i}nez-Pinedo, G. and Langanke, K. and Dean, D. J.},
  journal = {Astrophys. J. Suppl. Ser.},
  title   = {Competition of electron capture and beta-decay rates in supernova collapse},
  year    = {2000},
  pages   = {493},
  volume  = {126},
}

@Article{Giraud2022a,
  author        = {Giraud, S. and Zegers, R. G. T. and Brown, B. A. and Gabler, J. -M. and Lesniak, J. and Rebenstock, J. and Ney, E. M. and Engel, J. and Ravli{\'c}, A. and Paar, N.},
  journal       = {Physical Review C},
  title         = {{Finite-temperature electron-capture rates for neutron-rich nuclei near N=50 and effects on core-collapse supernova simulations}},
  year          = {2022},
  number        = {5},
  pages         = {055801},
  volume        = {105},
  archiveprefix = {arXiv},
  doi           = {10.1103/PhysRevC.105.055801},
  eprint        = {2112.01626},
  primaryclass  = {nucl-th},
}

@Article{FRDM2012,
  author  = {M{\"o}ller, P. and Sierk, A. J. and Ichikawa, T. and Sagawa, H.},
  journal = {At. Data Nucl. Data Tables},
  title   = {Nuclear ground-state masses and deformations: {FRDM}(2012)},
  year    = {2016},
  pages   = {1},
  volume  = {109--110},
}

@Article{Li2025a,
  author        = {Li, R. and others},
  journal       = {Physical Review C},
  title         = {{Simultaneous impacts of nuclear shell structure and collectivity on {\ensuremath{\beta}} decay: Evidence from Ga-80}},
  year          = {2025},
  number        = {3},
  pages         = {034303},
  volume        = {111},
  archiveprefix = {arXiv},
  doi           = {10.1103/PhysRevC.111.034303},
  eprint        = {2405.20490},
  primaryclass  = {nucl-ex},
}

@Article{Li2025b,
  author        = {Li, R. and others},
  journal       = {Physical Review C},
  title         = {{{\ensuremath{\beta}}-delayed spectroscopy of Ge-80 and competition between Gamow-Teller and first-forbidden transitions in Ga-80g+m~{\ensuremath{\beta}} decay}},
  year          = {2025},
  number        = {4},
  pages         = {044306},
  volume        = {112},
  archiveprefix = {arXiv},
  doi           = {10.1103/xtvt-qy6v},
  eprint        = {2504.02156},
  primaryclass  = {nucl-ex},
}

@Book{Suhonen2007,
  author    = {Suhonen, Jouni},
  publisher = {Springer},
  title     = {From Nucleons to Nucleus: Concepts of Microscopic Nuclear Theory},
  year      = {2007},
  address   = {Berlin, Germany},
  isbn      = {978-3-540-48861-3, 978-3-540-48859-0},
  series    = {Theoretical and Mathematical Physics},
  doi       = {10.1007/978-3-540-48861-3},
}

\end{document}